\pdfoutput=1
\documentclass{esannV2}
\usepackage{graphicx}
\usepackage[utf8]{inputenc}
\usepackage{amssymb,amsmath,array}
\usepackage{booktabs}
\usepackage{xcolor}
\usepackage[numbers,sort&compress]{natbib}
\usepackage{hyperref}

\graphicspath{{figures/}}

\providecommand{\ebxnum}[1]{%
  \ifcsname ebxnum@#1\endcsname\csname ebxnum@#1\endcsname\else\textbf{??#1??}\fi}
\providecommand{\ebxdef}[2]{\expandafter\gdef\csname ebxnum@#1\endcsname{#2}}

\ebxdef{esann-marg-vs-silo-AAV-liver-masked-mean}{0.698}
\ebxdef{esann-marg-vs-silo-AAV-liver-masked-mean-n}{20}
\ebxdef{esann-marg-vs-silo-AAV-liver-masked-mean-n-word}{20}
\ebxdef{esann-marg-vs-silo-AAV-liver-ours}{0.700}
\ebxdef{esann-marg-vs-silo-AAV-liver-ours-n}{20}
\ebxdef{esann-marg-vs-silo-AAV-liver-ours-n-word}{20}
\ebxdef{esann-marg-vs-silo-AAV-liver-silo}{0.693}
\ebxdef{esann-marg-vs-silo-AAV-liver-silo-n}{20}
\ebxdef{esann-marg-vs-silo-AAV-liver-silo-n-word}{20}
\ebxdef{esann-marg-vs-silo-AMIE-masked-mean}{0.257}
\ebxdef{esann-marg-vs-silo-AMIE-masked-mean-n}{20}
\ebxdef{esann-marg-vs-silo-AMIE-masked-mean-n-word}{20}
\ebxdef{esann-marg-vs-silo-AMIE-ours}{0.257}
\ebxdef{esann-marg-vs-silo-AMIE-ours-n}{20}
\ebxdef{esann-marg-vs-silo-AMIE-ours-n-word}{20}
\ebxdef{esann-marg-vs-silo-AMIE-silo}{0.255}
\ebxdef{esann-marg-vs-silo-AMIE-silo-n}{20}
\ebxdef{esann-marg-vs-silo-AMIE-silo-n-word}{20}
\ebxdef{esann-marg-vs-silo-E4B-masked-mean}{8.093}
\ebxdef{esann-marg-vs-silo-E4B-masked-mean-n}{20}
\ebxdef{esann-marg-vs-silo-E4B-masked-mean-n-word}{20}
\ebxdef{esann-marg-vs-silo-E4B-ours}{8.106}
\ebxdef{esann-marg-vs-silo-E4B-ours-n}{20}
\ebxdef{esann-marg-vs-silo-E4B-ours-n-word}{20}
\ebxdef{esann-marg-vs-silo-E4B-silo}{8.057}
\ebxdef{esann-marg-vs-silo-E4B-silo-n}{20}
\ebxdef{esann-marg-vs-silo-E4B-silo-n-word}{20}
\ebxdef{esann-marg-vs-silo-GFP-masked-mean}{3.616}
\ebxdef{esann-marg-vs-silo-GFP-masked-mean-n}{20}
\ebxdef{esann-marg-vs-silo-GFP-masked-mean-n-word}{20}
\ebxdef{esann-marg-vs-silo-GFP-ours}{3.616}
\ebxdef{esann-marg-vs-silo-GFP-ours-n}{20}
\ebxdef{esann-marg-vs-silo-GFP-ours-n-word}{20}
\ebxdef{esann-marg-vs-silo-GFP-silo}{3.615}
\ebxdef{esann-marg-vs-silo-GFP-silo-n}{20}
\ebxdef{esann-marg-vs-silo-GFP-silo-n-word}{20}
\ebxdef{esann-marg-vs-silo-LGK-masked-mean}{0.042}
\ebxdef{esann-marg-vs-silo-LGK-masked-mean-n}{20}
\ebxdef{esann-marg-vs-silo-LGK-masked-mean-n-word}{20}
\ebxdef{esann-marg-vs-silo-LGK-ours}{0.042}
\ebxdef{esann-marg-vs-silo-LGK-ours-n}{20}
\ebxdef{esann-marg-vs-silo-LGK-ours-n-word}{20}
\ebxdef{esann-marg-vs-silo-LGK-silo}{0.042}
\ebxdef{esann-marg-vs-silo-LGK-silo-n}{20}
\ebxdef{esann-marg-vs-silo-LGK-silo-n-word}{20}
\ebxdef{esann-marg-vs-silo-Pab1-masked-mean}{1.546}
\ebxdef{esann-marg-vs-silo-Pab1-masked-mean-n}{20}
\ebxdef{esann-marg-vs-silo-Pab1-masked-mean-n-word}{20}
\ebxdef{esann-marg-vs-silo-Pab1-ours}{1.606}
\ebxdef{esann-marg-vs-silo-Pab1-ours-n}{20}
\ebxdef{esann-marg-vs-silo-Pab1-ours-n-word}{20}
\ebxdef{esann-marg-vs-silo-Pab1-silo}{1.674}
\ebxdef{esann-marg-vs-silo-Pab1-silo-n}{20}
\ebxdef{esann-marg-vs-silo-Pab1-silo-n-word}{20}
\ebxdef{esann-marg-vs-silo-TEM-masked-mean}{1.231}
\ebxdef{esann-marg-vs-silo-TEM-masked-mean-n}{20}
\ebxdef{esann-marg-vs-silo-TEM-masked-mean-n-word}{20}
\ebxdef{esann-marg-vs-silo-TEM-ours}{1.231}
\ebxdef{esann-marg-vs-silo-TEM-ours-n}{20}
\ebxdef{esann-marg-vs-silo-TEM-ours-n-word}{20}
\ebxdef{esann-marg-vs-silo-TEM-silo}{1.231}
\ebxdef{esann-marg-vs-silo-TEM-silo-n}{20}
\ebxdef{esann-marg-vs-silo-TEM-silo-n-word}{20}
\ebxdef{esann-marg-vs-silo-UBE2I-masked-mean}{2.995}
\ebxdef{esann-marg-vs-silo-UBE2I-masked-mean-n}{20}
\ebxdef{esann-marg-vs-silo-UBE2I-masked-mean-n-word}{20}
\ebxdef{esann-marg-vs-silo-UBE2I-ours}{2.995}
\ebxdef{esann-marg-vs-silo-UBE2I-ours-n}{20}
\ebxdef{esann-marg-vs-silo-UBE2I-ours-n-word}{20}
\ebxdef{esann-marg-vs-silo-UBE2I-silo}{2.995}
\ebxdef{esann-marg-vs-silo-UBE2I-silo-n}{20}
\ebxdef{esann-marg-vs-silo-UBE2I-silo-n-word}{20}
\ebxdef{esann-marg-vs-silo-all-n-better}{1}
\ebxdef{esann-marg-vs-silo-all-n-better-word}{1}
\ebxdef{esann-marg-vs-silo-all-n-environments}{8}
\ebxdef{esann-marg-vs-silo-all-n-environments-word}{8}
\ebxdef{esann-marg-vs-silo-any-n-worse}{0}
\ebxdef{esann-marg-vs-silo-any-n-worse-word}{none}
\ebxdef{esann-marg-vs-silo-max-proposed-AAV-liver}{0.0046}
\ebxdef{esann-marg-vs-silo-max-proposed-AAV-liver-hi}{0.0124}
\ebxdef{esann-marg-vs-silo-max-proposed-AAV-liver-lo}{-0.0031}
\ebxdef{esann-marg-vs-silo-max-proposed-AAV-liver-n}{20}
\ebxdef{esann-marg-vs-silo-max-proposed-AAV-liver-n-word}{20}
\ebxdef{esann-marg-vs-silo-max-proposed-AMIE}{0.0008}
\ebxdef{esann-marg-vs-silo-max-proposed-AMIE-hi}{0.0029}
\ebxdef{esann-marg-vs-silo-max-proposed-AMIE-lo}{-0.0014}
\ebxdef{esann-marg-vs-silo-max-proposed-AMIE-n}{20}
\ebxdef{esann-marg-vs-silo-max-proposed-AMIE-n-word}{20}
\ebxdef{esann-marg-vs-silo-max-proposed-E4B}{0.026}
\ebxdef{esann-marg-vs-silo-max-proposed-E4B-hi}{0.052}
\ebxdef{esann-marg-vs-silo-max-proposed-E4B-lo}{0.001}
\ebxdef{esann-marg-vs-silo-max-proposed-E4B-n}{20}
\ebxdef{esann-marg-vs-silo-max-proposed-E4B-n-word}{20}
\ebxdef{esann-marg-vs-silo-max-proposed-GFP}{0.0008}
\ebxdef{esann-marg-vs-silo-max-proposed-GFP-hi}{0.0021}
\ebxdef{esann-marg-vs-silo-max-proposed-GFP-lo}{-0.0005}
\ebxdef{esann-marg-vs-silo-max-proposed-GFP-n}{20}
\ebxdef{esann-marg-vs-silo-max-proposed-GFP-n-word}{20}
\ebxdef{esann-marg-vs-silo-max-proposed-LGK}{0.00012}
\ebxdef{esann-marg-vs-silo-max-proposed-LGK-hi}{0.00095}
\ebxdef{esann-marg-vs-silo-max-proposed-LGK-lo}{-0.00084}
\ebxdef{esann-marg-vs-silo-max-proposed-LGK-n}{20}
\ebxdef{esann-marg-vs-silo-max-proposed-LGK-n-word}{20}
\ebxdef{esann-marg-vs-silo-max-proposed-Pab1}{-0.124}
\ebxdef{esann-marg-vs-silo-max-proposed-Pab1-hi}{0.050}
\ebxdef{esann-marg-vs-silo-max-proposed-Pab1-lo}{-0.318}
\ebxdef{esann-marg-vs-silo-max-proposed-Pab1-n}{20}
\ebxdef{esann-marg-vs-silo-max-proposed-Pab1-n-word}{20}
\ebxdef{esann-marg-vs-silo-max-proposed-TEM}{0.00017}
\ebxdef{esann-marg-vs-silo-max-proposed-TEM-hi}{0.00101}
\ebxdef{esann-marg-vs-silo-max-proposed-TEM-lo}{-0.00070}
\ebxdef{esann-marg-vs-silo-max-proposed-TEM-n}{20}
\ebxdef{esann-marg-vs-silo-max-proposed-TEM-n-word}{20}
\ebxdef{esann-marg-vs-silo-max-proposed-UBE2I}{-0.0002}
\ebxdef{esann-marg-vs-silo-max-proposed-UBE2I-hi}{0.0014}
\ebxdef{esann-marg-vs-silo-max-proposed-UBE2I-lo}{-0.0017}
\ebxdef{esann-marg-vs-silo-max-proposed-UBE2I-n}{20}
\ebxdef{esann-marg-vs-silo-max-proposed-UBE2I-n-word}{20}
\ebxdef{esann-marg-vs-silo-max-proposed-n-better}{1}
\ebxdef{esann-marg-vs-silo-max-proposed-n-better-word}{1}
\ebxdef{esann-marg-vs-silo-max-proposed-n-environments}{8}
\ebxdef{esann-marg-vs-silo-max-proposed-n-environments-word}{8}
\ebxdef{esann-marg-vs-silo-max-proposed-n-equal}{7}
\ebxdef{esann-marg-vs-silo-max-proposed-n-equal-word}{7}
\ebxdef{esann-marg-vs-silo-max-proposed-n-not-worse}{8}
\ebxdef{esann-marg-vs-silo-max-proposed-n-not-worse-word}{8}
\ebxdef{esann-marg-vs-silo-max-proposed-n-worse}{0}
\ebxdef{esann-marg-vs-silo-max-proposed-n-worse-word}{none}
\ebxdef{esann-marg-vs-silo-max-proposed-poi}{0.538}
\ebxdef{esann-marg-vs-silo-max-proposed-poi-hi}{0.597}
\ebxdef{esann-marg-vs-silo-max-proposed-poi-lo}{0.472}
\ebxdef{esann-marg-vs-silo-top100-proposed-AAV-liver}{0.0052}
\ebxdef{esann-marg-vs-silo-top100-proposed-AAV-liver-hi}{0.0127}
\ebxdef{esann-marg-vs-silo-top100-proposed-AAV-liver-lo}{-0.0019}
\ebxdef{esann-marg-vs-silo-top100-proposed-AAV-liver-n}{20}
\ebxdef{esann-marg-vs-silo-top100-proposed-AAV-liver-n-word}{20}
\ebxdef{esann-marg-vs-silo-top100-proposed-AMIE}{0.0019}
\ebxdef{esann-marg-vs-silo-top100-proposed-AMIE-hi}{0.0035}
\ebxdef{esann-marg-vs-silo-top100-proposed-AMIE-lo}{0.0001}
\ebxdef{esann-marg-vs-silo-top100-proposed-AMIE-n}{20}
\ebxdef{esann-marg-vs-silo-top100-proposed-AMIE-n-word}{20}
\ebxdef{esann-marg-vs-silo-top100-proposed-E4B}{0.036}
\ebxdef{esann-marg-vs-silo-top100-proposed-E4B-hi}{0.074}
\ebxdef{esann-marg-vs-silo-top100-proposed-E4B-lo}{0.000}
\ebxdef{esann-marg-vs-silo-top100-proposed-E4B-n}{20}
\ebxdef{esann-marg-vs-silo-top100-proposed-E4B-n-word}{20}
\ebxdef{esann-marg-vs-silo-top100-proposed-GFP}{0.0008}
\ebxdef{esann-marg-vs-silo-top100-proposed-GFP-hi}{0.0022}
\ebxdef{esann-marg-vs-silo-top100-proposed-GFP-lo}{-0.0007}
\ebxdef{esann-marg-vs-silo-top100-proposed-GFP-n}{20}
\ebxdef{esann-marg-vs-silo-top100-proposed-GFP-n-word}{20}
\ebxdef{esann-marg-vs-silo-top100-proposed-LGK}{-0.00014}
\ebxdef{esann-marg-vs-silo-top100-proposed-LGK-hi}{0.00067}
\ebxdef{esann-marg-vs-silo-top100-proposed-LGK-lo}{-0.00098}
\ebxdef{esann-marg-vs-silo-top100-proposed-LGK-n}{20}
\ebxdef{esann-marg-vs-silo-top100-proposed-LGK-n-word}{20}
\ebxdef{esann-marg-vs-silo-top100-proposed-Pab1}{-0.129}
\ebxdef{esann-marg-vs-silo-top100-proposed-Pab1-hi}{0.064}
\ebxdef{esann-marg-vs-silo-top100-proposed-Pab1-lo}{-0.334}
\ebxdef{esann-marg-vs-silo-top100-proposed-Pab1-n}{20}
\ebxdef{esann-marg-vs-silo-top100-proposed-Pab1-n-word}{20}
\ebxdef{esann-marg-vs-silo-top100-proposed-TEM}{-0.00002}
\ebxdef{esann-marg-vs-silo-top100-proposed-TEM-hi}{0.00086}
\ebxdef{esann-marg-vs-silo-top100-proposed-TEM-lo}{-0.00087}
\ebxdef{esann-marg-vs-silo-top100-proposed-TEM-n}{20}
\ebxdef{esann-marg-vs-silo-top100-proposed-TEM-n-word}{20}
\ebxdef{esann-marg-vs-silo-top100-proposed-UBE2I}{0.0003}
\ebxdef{esann-marg-vs-silo-top100-proposed-UBE2I-hi}{0.0016}
\ebxdef{esann-marg-vs-silo-top100-proposed-UBE2I-lo}{-0.0009}
\ebxdef{esann-marg-vs-silo-top100-proposed-UBE2I-n}{20}
\ebxdef{esann-marg-vs-silo-top100-proposed-UBE2I-n-word}{20}
\ebxdef{esann-marg-vs-silo-top100-proposed-n-better}{2}
\ebxdef{esann-marg-vs-silo-top100-proposed-n-better-word}{2}
\ebxdef{esann-marg-vs-silo-top100-proposed-n-environments}{8}
\ebxdef{esann-marg-vs-silo-top100-proposed-n-environments-word}{8}
\ebxdef{esann-marg-vs-silo-top100-proposed-n-equal}{6}
\ebxdef{esann-marg-vs-silo-top100-proposed-n-equal-word}{6}
\ebxdef{esann-marg-vs-silo-top100-proposed-n-not-worse}{8}
\ebxdef{esann-marg-vs-silo-top100-proposed-n-not-worse-word}{8}
\ebxdef{esann-marg-vs-silo-top100-proposed-n-worse}{0}
\ebxdef{esann-marg-vs-silo-top100-proposed-n-worse-word}{none}
\ebxdef{esann-marg-vs-silo-top100-proposed-poi}{0.552}
\ebxdef{esann-marg-vs-silo-top100-proposed-poi-hi}{0.613}
\ebxdef{esann-marg-vs-silo-top100-proposed-poi-lo}{0.488}
\ebxdef{esann-max-AAV-liver-adalead}{0.695}
\ebxdef{esann-max-AAV-liver-adalead-sd}{0.020}
\ebxdef{esann-max-AAV-liver-bo}{0.479}
\ebxdef{esann-max-AAV-liver-bo-sd}{0.065}
\ebxdef{esann-max-AAV-liver-cmaes}{0.441}
\ebxdef{esann-max-AAV-liver-cmaes-sd}{0.041}
\ebxdef{esann-max-AAV-liver-delta-cs}{0.709}
\ebxdef{esann-max-AAV-liver-delta-cs-sd}{0.016}
\ebxdef{esann-max-AAV-liver-genetic}{0.601}
\ebxdef{esann-max-AAV-liver-genetic-sd}{0.023}
\ebxdef{esann-max-AAV-liver-ideas}{0.211}
\ebxdef{esann-max-AAV-liver-ideas-sd}{0.165}
\ebxdef{esann-max-AAV-liver-ours}{0.743}
\ebxdef{esann-max-AAV-liver-ours-sd}{0.022}
\ebxdef{esann-max-AAV-liver-pex}{0.656}
\ebxdef{esann-max-AAV-liver-pex-sd}{0.015}
\ebxdef{esann-max-AAV-liver-ppo}{0.341}
\ebxdef{esann-max-AAV-liver-ppo-sd}{0.104}
\ebxdef{esann-max-AAV-liver-prospero}{0.716}
\ebxdef{esann-max-AAV-liver-prospero-sd}{0.021}
\ebxdef{esann-max-AAV-liver-random}{0.479}
\ebxdef{esann-max-AAV-liver-random-sd}{0.015}
\ebxdef{esann-max-AAV-liver-silo}{0.734}
\ebxdef{esann-max-AAV-liver-silo-sd}{0.015}
\ebxdef{esann-max-AMIE-adalead}{0.238}
\ebxdef{esann-max-AMIE-adalead-sd}{0.004}
\ebxdef{esann-max-AMIE-bo}{-0.231}
\ebxdef{esann-max-AMIE-bo-sd}{0.746}
\ebxdef{esann-max-AMIE-cmaes}{-6.204}
\ebxdef{esann-max-AMIE-cmaes-sd}{0.632}
\ebxdef{esann-max-AMIE-delta-cs}{0.224}
\ebxdef{esann-max-AMIE-delta-cs-sd}{0.003}
\ebxdef{esann-max-AMIE-genetic}{0.218}
\ebxdef{esann-max-AMIE-genetic-sd}{0.008}
\ebxdef{esann-max-AMIE-ideas}{0.204}
\ebxdef{esann-max-AMIE-ideas-sd}{0.018}
\ebxdef{esann-max-AMIE-ours}{0.262}
\ebxdef{esann-max-AMIE-ours-sd}{0.003}
\ebxdef{esann-max-AMIE-pex}{0.247}
\ebxdef{esann-max-AMIE-pex-sd}{0.004}
\ebxdef{esann-max-AMIE-ppo}{-3.061}
\ebxdef{esann-max-AMIE-ppo-sd}{2.039}
\ebxdef{esann-max-AMIE-prospero}{0.242}
\ebxdef{esann-max-AMIE-prospero-sd}{0.007}
\ebxdef{esann-max-AMIE-random}{0.213}
\ebxdef{esann-max-AMIE-random-sd}{0.008}
\ebxdef{esann-max-AMIE-silo}{0.260}
\ebxdef{esann-max-AMIE-silo-sd}{0.003}
\ebxdef{esann-max-E4B-adalead}{8.027}
\ebxdef{esann-max-E4B-adalead-sd}{0.053}
\ebxdef{esann-max-E4B-bo}{7.385}
\ebxdef{esann-max-E4B-bo-sd}{0.443}
\ebxdef{esann-max-E4B-cmaes}{4.898}
\ebxdef{esann-max-E4B-cmaes-sd}{1.038}
\ebxdef{esann-max-E4B-delta-cs}{8.028}
\ebxdef{esann-max-E4B-delta-cs-sd}{0.063}
\ebxdef{esann-max-E4B-genetic}{7.181}
\ebxdef{esann-max-E4B-genetic-sd}{0.492}
\ebxdef{esann-max-E4B-ideas}{7.414}
\ebxdef{esann-max-E4B-ideas-sd}{0.154}
\ebxdef{esann-max-E4B-ours}{8.159}
\ebxdef{esann-max-E4B-ours-sd}{0.043}
\ebxdef{esann-max-E4B-pex}{8.090}
\ebxdef{esann-max-E4B-pex-sd}{0.044}
\ebxdef{esann-max-E4B-ppo}{4.418}
\ebxdef{esann-max-E4B-ppo-sd}{2.650}
\ebxdef{esann-max-E4B-prospero}{8.121}
\ebxdef{esann-max-E4B-prospero-sd}{0.028}
\ebxdef{esann-max-E4B-random}{5.064}
\ebxdef{esann-max-E4B-random-sd}{1.021}
\ebxdef{esann-max-E4B-silo}{8.128}
\ebxdef{esann-max-E4B-silo-sd}{0.042}
\ebxdef{esann-max-GFP-adalead}{3.584}
\ebxdef{esann-max-GFP-adalead-sd}{0.003}
\ebxdef{esann-max-GFP-bo}{3.580}
\ebxdef{esann-max-GFP-bo-sd}{0.008}
\ebxdef{esann-max-GFP-cmaes}{2.186}
\ebxdef{esann-max-GFP-cmaes-sd}{0.258}
\ebxdef{esann-max-GFP-delta-cs}{3.596}
\ebxdef{esann-max-GFP-delta-cs-sd}{0.004}
\ebxdef{esann-max-GFP-genetic}{3.533}
\ebxdef{esann-max-GFP-genetic-sd}{0.044}
\ebxdef{esann-max-GFP-ideas}{3.581}
\ebxdef{esann-max-GFP-ideas-sd}{0.004}
\ebxdef{esann-max-GFP-ours}{3.618}
\ebxdef{esann-max-GFP-ours-sd}{0.002}
\ebxdef{esann-max-GFP-pex}{3.608}
\ebxdef{esann-max-GFP-pex-sd}{0.002}
\ebxdef{esann-max-GFP-ppo}{3.542}
\ebxdef{esann-max-GFP-ppo-sd}{0.135}
\ebxdef{esann-max-GFP-prospero}{3.616}
\ebxdef{esann-max-GFP-prospero-sd}{0.002}
\ebxdef{esann-max-GFP-random}{3.533}
\ebxdef{esann-max-GFP-random-sd}{0.028}
\ebxdef{esann-max-GFP-silo}{3.617}
\ebxdef{esann-max-GFP-silo-sd}{0.002}
\ebxdef{esann-max-LGK-adalead}{0.039}
\ebxdef{esann-max-LGK-adalead-sd}{0.002}
\ebxdef{esann-max-LGK-bo}{-0.003}
\ebxdef{esann-max-LGK-bo-sd}{0.110}
\ebxdef{esann-max-LGK-cmaes}{-1.030}
\ebxdef{esann-max-LGK-cmaes-sd}{0.111}
\ebxdef{esann-max-LGK-delta-cs}{0.029}
\ebxdef{esann-max-LGK-delta-cs-sd}{0.002}
\ebxdef{esann-max-LGK-genetic}{0.028}
\ebxdef{esann-max-LGK-genetic-sd}{0.004}
\ebxdef{esann-max-LGK-ideas}{0.040}
\ebxdef{esann-max-LGK-ideas-sd}{0.002}
\ebxdef{esann-max-LGK-ours}{0.043}
\ebxdef{esann-max-LGK-ours-sd}{0.002}
\ebxdef{esann-max-LGK-pex}{0.037}
\ebxdef{esann-max-LGK-pex-sd}{0.001}
\ebxdef{esann-max-LGK-ppo}{0.022}
\ebxdef{esann-max-LGK-ppo-sd}{0.009}
\ebxdef{esann-max-LGK-prospero}{0.043}
\ebxdef{esann-max-LGK-prospero-sd}{0.002}
\ebxdef{esann-max-LGK-random}{0.022}
\ebxdef{esann-max-LGK-random-sd}{0.001}
\ebxdef{esann-max-LGK-silo}{0.043}
\ebxdef{esann-max-LGK-silo-sd}{0.002}
\ebxdef{esann-max-Pab1-adalead}{1.341}
\ebxdef{esann-max-Pab1-adalead-sd}{0.383}
\ebxdef{esann-max-Pab1-bo}{0.670}
\ebxdef{esann-max-Pab1-bo-sd}{0.130}
\ebxdef{esann-max-Pab1-cmaes}{0.599}
\ebxdef{esann-max-Pab1-cmaes-sd}{0.101}
\ebxdef{esann-max-Pab1-delta-cs}{0.691}
\ebxdef{esann-max-Pab1-delta-cs-sd}{0.262}
\ebxdef{esann-max-Pab1-genetic}{0.566}
\ebxdef{esann-max-Pab1-genetic-sd}{0.164}
\ebxdef{esann-max-Pab1-ideas}{0.953}
\ebxdef{esann-max-Pab1-ideas-sd}{0.074}
\ebxdef{esann-max-Pab1-ours}{1.719}
\ebxdef{esann-max-Pab1-ours-sd}{0.365}
\ebxdef{esann-max-Pab1-pex}{1.379}
\ebxdef{esann-max-Pab1-pex-sd}{0.328}
\ebxdef{esann-max-Pab1-ppo}{0.627}
\ebxdef{esann-max-Pab1-ppo-sd}{0.118}
\ebxdef{esann-max-Pab1-prospero}{1.318}
\ebxdef{esann-max-Pab1-prospero-sd}{0.260}
\ebxdef{esann-max-Pab1-random}{0.759}
\ebxdef{esann-max-Pab1-random-sd}{0.135}
\ebxdef{esann-max-Pab1-silo}{1.799}
\ebxdef{esann-max-Pab1-silo-sd}{0.428}
\ebxdef{esann-max-TEM-adalead}{1.229}
\ebxdef{esann-max-TEM-adalead-sd}{0.001}
\ebxdef{esann-max-TEM-bo}{0.563}
\ebxdef{esann-max-TEM-bo-sd}{0.437}
\ebxdef{esann-max-TEM-cmaes}{0.041}
\ebxdef{esann-max-TEM-cmaes-sd}{0.012}
\ebxdef{esann-max-TEM-delta-cs}{1.225}
\ebxdef{esann-max-TEM-delta-cs-sd}{0.006}
\ebxdef{esann-max-TEM-genetic}{1.161}
\ebxdef{esann-max-TEM-genetic-sd}{0.169}
\ebxdef{esann-max-TEM-ideas}{0.650}
\ebxdef{esann-max-TEM-ideas-sd}{0.153}
\ebxdef{esann-max-TEM-ours}{1.233}
\ebxdef{esann-max-TEM-ours-sd}{0.001}
\ebxdef{esann-max-TEM-pex}{1.232}
\ebxdef{esann-max-TEM-pex-sd}{0.001}
\ebxdef{esann-max-TEM-ppo}{0.272}
\ebxdef{esann-max-TEM-ppo-sd}{0.290}
\ebxdef{esann-max-TEM-prospero}{1.231}
\ebxdef{esann-max-TEM-prospero-sd}{0.002}
\ebxdef{esann-max-TEM-random}{1.204}
\ebxdef{esann-max-TEM-random-sd}{0.007}
\ebxdef{esann-max-TEM-silo}{1.233}
\ebxdef{esann-max-TEM-silo-sd}{0.001}
\ebxdef{esann-max-UBE2I-adalead}{2.986}
\ebxdef{esann-max-UBE2I-adalead-sd}{0.003}
\ebxdef{esann-max-UBE2I-bo}{2.937}
\ebxdef{esann-max-UBE2I-bo-sd}{0.080}
\ebxdef{esann-max-UBE2I-cmaes}{2.183}
\ebxdef{esann-max-UBE2I-cmaes-sd}{0.874}
\ebxdef{esann-max-UBE2I-delta-cs}{2.979}
\ebxdef{esann-max-UBE2I-delta-cs-sd}{0.006}
\ebxdef{esann-max-UBE2I-genetic}{2.841}
\ebxdef{esann-max-UBE2I-genetic-sd}{0.121}
\ebxdef{esann-max-UBE2I-ideas}{2.974}
\ebxdef{esann-max-UBE2I-ideas-sd}{0.009}
\ebxdef{esann-max-UBE2I-ours}{2.997}
\ebxdef{esann-max-UBE2I-ours-sd}{0.002}
\ebxdef{esann-max-UBE2I-pex}{2.993}
\ebxdef{esann-max-UBE2I-pex-sd}{0.002}
\ebxdef{esann-max-UBE2I-ppo}{2.666}
\ebxdef{esann-max-UBE2I-ppo-sd}{0.665}
\ebxdef{esann-max-UBE2I-prospero}{2.992}
\ebxdef{esann-max-UBE2I-prospero-sd}{0.004}
\ebxdef{esann-max-UBE2I-random}{2.980}
\ebxdef{esann-max-UBE2I-random-sd}{0.004}
\ebxdef{esann-max-UBE2I-silo}{2.997}
\ebxdef{esann-max-UBE2I-silo-sd}{0.003}
\ebxdef{esann-max-adalead-n-below-round0}{1}
\ebxdef{esann-max-adalead-n-below-round0-word}{1}
\ebxdef{esann-max-bo-n-below-round0}{7}
\ebxdef{esann-max-bo-n-below-round0-word}{7}
\ebxdef{esann-max-cmaes-n-below-round0}{8}
\ebxdef{esann-max-cmaes-n-below-round0-word}{8}
\ebxdef{esann-max-delta-cs-n-below-round0}{3}
\ebxdef{esann-max-delta-cs-n-below-round0-word}{3}
\ebxdef{esann-max-genetic-n-below-round0}{6}
\ebxdef{esann-max-genetic-n-below-round0-word}{6}
\ebxdef{esann-max-ideas-n-below-round0}{5}
\ebxdef{esann-max-ideas-n-below-round0-word}{5}
\ebxdef{esann-max-n-environments}{8}
\ebxdef{esann-max-n-environments-word}{8}
\ebxdef{esann-max-ours-n-below-round0}{0}
\ebxdef{esann-max-ours-n-below-round0-word}{none}
\ebxdef{esann-max-pex-n-below-round0}{0}
\ebxdef{esann-max-pex-n-below-round0-word}{none}
\ebxdef{esann-max-ppo-n-below-round0}{7}
\ebxdef{esann-max-ppo-n-below-round0-word}{7}
\ebxdef{esann-max-prospero-n-below-round0}{0}
\ebxdef{esann-max-prospero-n-below-round0-word}{none}
\ebxdef{esann-max-random-n-below-round0}{6}
\ebxdef{esann-max-random-n-below-round0-word}{6}
\ebxdef{esann-max-silo-n-below-round0}{0}
\ebxdef{esann-max-silo-n-below-round0-word}{none}
\ebxdef{esann-top100-AAV-liver-adalead}{0.658}
\ebxdef{esann-top100-AAV-liver-adalead-sd}{0.020}
\ebxdef{esann-top100-AAV-liver-bo}{0.019}
\ebxdef{esann-top100-AAV-liver-bo-sd}{0.011}
\ebxdef{esann-top100-AAV-liver-cmaes}{0.142}
\ebxdef{esann-top100-AAV-liver-cmaes-sd}{0.039}
\ebxdef{esann-top100-AAV-liver-delta-cs}{0.670}
\ebxdef{esann-top100-AAV-liver-delta-cs-sd}{0.015}
\ebxdef{esann-top100-AAV-liver-genetic}{0.551}
\ebxdef{esann-top100-AAV-liver-genetic-sd}{0.016}
\ebxdef{esann-top100-AAV-liver-ideas}{0.003}
\ebxdef{esann-top100-AAV-liver-ideas-sd}{0.003}
\ebxdef{esann-top100-AAV-liver-ours}{0.700}
\ebxdef{esann-top100-AAV-liver-ours-sd}{0.021}
\ebxdef{esann-top100-AAV-liver-pex}{0.608}
\ebxdef{esann-top100-AAV-liver-pex-sd}{0.013}
\ebxdef{esann-top100-AAV-liver-ppo}{0.217}
\ebxdef{esann-top100-AAV-liver-ppo-sd}{0.135}
\ebxdef{esann-top100-AAV-liver-prospero}{0.680}
\ebxdef{esann-top100-AAV-liver-prospero-sd}{0.022}
\ebxdef{esann-top100-AAV-liver-random}{0.270}
\ebxdef{esann-top100-AAV-liver-random-sd}{0.008}
\ebxdef{esann-top100-AAV-liver-silo}{0.693}
\ebxdef{esann-top100-AAV-liver-silo-sd}{0.016}
\ebxdef{esann-top100-AMIE-adalead}{0.231}
\ebxdef{esann-top100-AMIE-adalead-sd}{0.003}
\ebxdef{esann-top100-AMIE-bo}{-2.868}
\ebxdef{esann-top100-AMIE-bo-sd}{1.057}
\ebxdef{esann-top100-AMIE-cmaes}{-8.185}
\ebxdef{esann-top100-AMIE-cmaes-sd}{0.231}
\ebxdef{esann-top100-AMIE-delta-cs}{0.198}
\ebxdef{esann-top100-AMIE-delta-cs-sd}{0.012}
\ebxdef{esann-top100-AMIE-genetic}{0.166}
\ebxdef{esann-top100-AMIE-genetic-sd}{0.029}
\ebxdef{esann-top100-AMIE-ideas}{-0.635}
\ebxdef{esann-top100-AMIE-ideas-sd}{0.315}
\ebxdef{esann-top100-AMIE-ours}{0.257}
\ebxdef{esann-top100-AMIE-ours-sd}{0.003}
\ebxdef{esann-top100-AMIE-pex}{0.239}
\ebxdef{esann-top100-AMIE-pex-sd}{0.003}
\ebxdef{esann-top100-AMIE-ppo}{-5.842}
\ebxdef{esann-top100-AMIE-ppo-sd}{1.942}
\ebxdef{esann-top100-AMIE-prospero}{0.231}
\ebxdef{esann-top100-AMIE-prospero-sd}{0.010}
\ebxdef{esann-top100-AMIE-random}{0.090}
\ebxdef{esann-top100-AMIE-random-sd}{0.005}
\ebxdef{esann-top100-AMIE-silo}{0.255}
\ebxdef{esann-top100-AMIE-silo-sd}{0.003}
\ebxdef{esann-top100-E4B-adalead}{7.848}
\ebxdef{esann-top100-E4B-adalead-sd}{0.057}
\ebxdef{esann-top100-E4B-bo}{3.313}
\ebxdef{esann-top100-E4B-bo-sd}{1.418}
\ebxdef{esann-top100-E4B-cmaes}{1.450}
\ebxdef{esann-top100-E4B-cmaes-sd}{0.553}
\ebxdef{esann-top100-E4B-delta-cs}{7.881}
\ebxdef{esann-top100-E4B-delta-cs-sd}{0.080}
\ebxdef{esann-top100-E4B-genetic}{6.571}
\ebxdef{esann-top100-E4B-genetic-sd}{0.766}
\ebxdef{esann-top100-E4B-ideas}{6.039}
\ebxdef{esann-top100-E4B-ideas-sd}{0.863}
\ebxdef{esann-top100-E4B-ours}{8.106}
\ebxdef{esann-top100-E4B-ours-sd}{0.056}
\ebxdef{esann-top100-E4B-pex}{7.947}
\ebxdef{esann-top100-E4B-pex-sd}{0.059}
\ebxdef{esann-top100-E4B-ppo}{1.664}
\ebxdef{esann-top100-E4B-ppo-sd}{2.237}
\ebxdef{esann-top100-E4B-prospero}{8.042}
\ebxdef{esann-top100-E4B-prospero-sd}{0.034}
\ebxdef{esann-top100-E4B-random}{1.161}
\ebxdef{esann-top100-E4B-random-sd}{0.147}
\ebxdef{esann-top100-E4B-silo}{8.057}
\ebxdef{esann-top100-E4B-silo-sd}{0.058}
\ebxdef{esann-top100-GFP-adalead}{3.572}
\ebxdef{esann-top100-GFP-adalead-sd}{0.002}
\ebxdef{esann-top100-GFP-bo}{3.304}
\ebxdef{esann-top100-GFP-bo-sd}{0.259}
\ebxdef{esann-top100-GFP-cmaes}{1.797}
\ebxdef{esann-top100-GFP-cmaes-sd}{0.032}
\ebxdef{esann-top100-GFP-delta-cs}{3.584}
\ebxdef{esann-top100-GFP-delta-cs-sd}{0.005}
\ebxdef{esann-top100-GFP-genetic}{3.402}
\ebxdef{esann-top100-GFP-genetic-sd}{0.277}
\ebxdef{esann-top100-GFP-ideas}{3.529}
\ebxdef{esann-top100-GFP-ideas-sd}{0.011}
\ebxdef{esann-top100-GFP-ours}{3.616}
\ebxdef{esann-top100-GFP-ours-sd}{0.002}
\ebxdef{esann-top100-GFP-pex}{3.602}
\ebxdef{esann-top100-GFP-pex-sd}{0.002}
\ebxdef{esann-top100-GFP-ppo}{3.230}
\ebxdef{esann-top100-GFP-ppo-sd}{0.621}
\ebxdef{esann-top100-GFP-prospero}{3.613}
\ebxdef{esann-top100-GFP-prospero-sd}{0.002}
\ebxdef{esann-top100-GFP-random}{1.969}
\ebxdef{esann-top100-GFP-random-sd}{0.062}
\ebxdef{esann-top100-GFP-silo}{3.615}
\ebxdef{esann-top100-GFP-silo-sd}{0.002}
\ebxdef{esann-top100-LGK-adalead}{0.037}
\ebxdef{esann-top100-LGK-adalead-sd}{0.002}
\ebxdef{esann-top100-LGK-bo}{-0.293}
\ebxdef{esann-top100-LGK-bo-sd}{0.311}
\ebxdef{esann-top100-LGK-cmaes}{-1.361}
\ebxdef{esann-top100-LGK-cmaes-sd}{0.033}
\ebxdef{esann-top100-LGK-delta-cs}{0.020}
\ebxdef{esann-top100-LGK-delta-cs-sd}{0.004}
\ebxdef{esann-top100-LGK-genetic}{0.016}
\ebxdef{esann-top100-LGK-genetic-sd}{0.012}
\ebxdef{esann-top100-LGK-ideas}{0.035}
\ebxdef{esann-top100-LGK-ideas-sd}{0.003}
\ebxdef{esann-top100-LGK-ours}{0.042}
\ebxdef{esann-top100-LGK-ours-sd}{0.002}
\ebxdef{esann-top100-LGK-pex}{0.034}
\ebxdef{esann-top100-LGK-pex-sd}{0.001}
\ebxdef{esann-top100-LGK-ppo}{-0.164}
\ebxdef{esann-top100-LGK-ppo-sd}{0.298}
\ebxdef{esann-top100-LGK-prospero}{0.041}
\ebxdef{esann-top100-LGK-prospero-sd}{0.002}
\ebxdef{esann-top100-LGK-random}{-0.005}
\ebxdef{esann-top100-LGK-random-sd}{0.002}
\ebxdef{esann-top100-LGK-silo}{0.042}
\ebxdef{esann-top100-LGK-silo-sd}{0.002}
\ebxdef{esann-top100-Pab1-adalead}{1.186}
\ebxdef{esann-top100-Pab1-adalead-sd}{0.401}
\ebxdef{esann-top100-Pab1-bo}{0.242}
\ebxdef{esann-top100-Pab1-bo-sd}{0.100}
\ebxdef{esann-top100-Pab1-cmaes}{0.299}
\ebxdef{esann-top100-Pab1-cmaes-sd}{0.083}
\ebxdef{esann-top100-Pab1-delta-cs}{0.488}
\ebxdef{esann-top100-Pab1-delta-cs-sd}{0.312}
\ebxdef{esann-top100-Pab1-genetic}{0.245}
\ebxdef{esann-top100-Pab1-genetic-sd}{0.135}
\ebxdef{esann-top100-Pab1-ideas}{0.759}
\ebxdef{esann-top100-Pab1-ideas-sd}{0.035}
\ebxdef{esann-top100-Pab1-ours}{1.606}
\ebxdef{esann-top100-Pab1-ours-sd}{0.362}
\ebxdef{esann-top100-Pab1-pex}{1.141}
\ebxdef{esann-top100-Pab1-pex-sd}{0.279}
\ebxdef{esann-top100-Pab1-ppo}{0.262}
\ebxdef{esann-top100-Pab1-ppo-sd}{0.093}
\ebxdef{esann-top100-Pab1-prospero}{1.258}
\ebxdef{esann-top100-Pab1-prospero-sd}{0.247}
\ebxdef{esann-top100-Pab1-random}{0.131}
\ebxdef{esann-top100-Pab1-random-sd}{0.016}
\ebxdef{esann-top100-Pab1-silo}{1.674}
\ebxdef{esann-top100-Pab1-silo-sd}{0.436}
\ebxdef{esann-top100-TEM-adalead}{1.206}
\ebxdef{esann-top100-TEM-adalead-sd}{0.002}
\ebxdef{esann-top100-TEM-bo}{0.123}
\ebxdef{esann-top100-TEM-bo-sd}{0.174}
\ebxdef{esann-top100-TEM-cmaes}{0.016}
\ebxdef{esann-top100-TEM-cmaes-sd}{0.002}
\ebxdef{esann-top100-TEM-delta-cs}{1.207}
\ebxdef{esann-top100-TEM-delta-cs-sd}{0.009}
\ebxdef{esann-top100-TEM-genetic}{1.025}
\ebxdef{esann-top100-TEM-genetic-sd}{0.184}
\ebxdef{esann-top100-TEM-ideas}{0.138}
\ebxdef{esann-top100-TEM-ideas-sd}{0.067}
\ebxdef{esann-top100-TEM-ours}{1.231}
\ebxdef{esann-top100-TEM-ours-sd}{0.002}
\ebxdef{esann-top100-TEM-pex}{1.229}
\ebxdef{esann-top100-TEM-pex-sd}{0.001}
\ebxdef{esann-top100-TEM-ppo}{0.058}
\ebxdef{esann-top100-TEM-ppo-sd}{0.039}
\ebxdef{esann-top100-TEM-prospero}{1.210}
\ebxdef{esann-top100-TEM-prospero-sd}{0.018}
\ebxdef{esann-top100-TEM-random}{0.950}
\ebxdef{esann-top100-TEM-random-sd}{0.019}
\ebxdef{esann-top100-TEM-silo}{1.231}
\ebxdef{esann-top100-TEM-silo-sd}{0.002}
\ebxdef{esann-top100-UBE2I-adalead}{2.979}
\ebxdef{esann-top100-UBE2I-adalead-sd}{0.004}
\ebxdef{esann-top100-UBE2I-bo}{2.307}
\ebxdef{esann-top100-UBE2I-bo-sd}{0.481}
\ebxdef{esann-top100-UBE2I-cmaes}{1.053}
\ebxdef{esann-top100-UBE2I-cmaes-sd}{0.973}
\ebxdef{esann-top100-UBE2I-delta-cs}{2.967}
\ebxdef{esann-top100-UBE2I-delta-cs-sd}{0.010}
\ebxdef{esann-top100-UBE2I-genetic}{2.742}
\ebxdef{esann-top100-UBE2I-genetic-sd}{0.141}
\ebxdef{esann-top100-UBE2I-ideas}{2.865}
\ebxdef{esann-top100-UBE2I-ideas-sd}{0.023}
\ebxdef{esann-top100-UBE2I-ours}{2.995}
\ebxdef{esann-top100-UBE2I-ours-sd}{0.002}
\ebxdef{esann-top100-UBE2I-pex}{2.989}
\ebxdef{esann-top100-UBE2I-pex-sd}{0.001}
\ebxdef{esann-top100-UBE2I-ppo}{1.703}
\ebxdef{esann-top100-UBE2I-ppo-sd}{0.854}
\ebxdef{esann-top100-UBE2I-prospero}{2.986}
\ebxdef{esann-top100-UBE2I-prospero-sd}{0.005}
\ebxdef{esann-top100-UBE2I-random}{1.859}
\ebxdef{esann-top100-UBE2I-random-sd}{0.087}
\ebxdef{esann-top100-UBE2I-silo}{2.995}
\ebxdef{esann-top100-UBE2I-silo-sd}{0.002}
\ebxdef{esann-top100-adalead-n-below-round0}{2}
\ebxdef{esann-top100-adalead-n-below-round0-word}{2}
\ebxdef{esann-top100-bo-n-below-round0}{8}
\ebxdef{esann-top100-bo-n-below-round0-word}{8}
\ebxdef{esann-top100-cmaes-n-below-round0}{8}
\ebxdef{esann-top100-cmaes-n-below-round0-word}{8}
\ebxdef{esann-top100-delta-cs-n-below-round0}{4}
\ebxdef{esann-top100-delta-cs-n-below-round0-word}{4}
\ebxdef{esann-top100-genetic-n-below-round0}{7}
\ebxdef{esann-top100-genetic-n-below-round0-word}{7}
\ebxdef{esann-top100-ideas-n-below-round0}{7}
\ebxdef{esann-top100-ideas-n-below-round0-word}{7}
\ebxdef{esann-top100-main-AAV-liver-masked-mean}{0.698}
\ebxdef{esann-top100-main-AAV-liver-masked-mean-n}{20}
\ebxdef{esann-top100-main-AAV-liver-masked-mean-n-word}{20}
\ebxdef{esann-top100-main-AAV-liver-ours}{0.700}
\ebxdef{esann-top100-main-AAV-liver-ours-n}{20}
\ebxdef{esann-top100-main-AAV-liver-ours-n-word}{20}
\ebxdef{esann-top100-main-AAV-liver-silo}{0.693}
\ebxdef{esann-top100-main-AAV-liver-silo-n}{20}
\ebxdef{esann-top100-main-AAV-liver-silo-n-word}{20}
\ebxdef{esann-top100-main-AMIE-masked-mean}{0.257}
\ebxdef{esann-top100-main-AMIE-masked-mean-n}{20}
\ebxdef{esann-top100-main-AMIE-masked-mean-n-word}{20}
\ebxdef{esann-top100-main-AMIE-ours}{0.257}
\ebxdef{esann-top100-main-AMIE-ours-n}{20}
\ebxdef{esann-top100-main-AMIE-ours-n-word}{20}
\ebxdef{esann-top100-main-AMIE-silo}{0.255}
\ebxdef{esann-top100-main-AMIE-silo-n}{20}
\ebxdef{esann-top100-main-AMIE-silo-n-word}{20}
\ebxdef{esann-top100-main-E4B-masked-mean}{8.093}
\ebxdef{esann-top100-main-E4B-masked-mean-n}{20}
\ebxdef{esann-top100-main-E4B-masked-mean-n-word}{20}
\ebxdef{esann-top100-main-E4B-ours}{8.106}
\ebxdef{esann-top100-main-E4B-ours-n}{20}
\ebxdef{esann-top100-main-E4B-ours-n-word}{20}
\ebxdef{esann-top100-main-E4B-silo}{8.057}
\ebxdef{esann-top100-main-E4B-silo-n}{20}
\ebxdef{esann-top100-main-E4B-silo-n-word}{20}
\ebxdef{esann-top100-main-GFP-masked-mean}{3.616}
\ebxdef{esann-top100-main-GFP-masked-mean-n}{20}
\ebxdef{esann-top100-main-GFP-masked-mean-n-word}{20}
\ebxdef{esann-top100-main-GFP-ours}{3.616}
\ebxdef{esann-top100-main-GFP-ours-n}{20}
\ebxdef{esann-top100-main-GFP-ours-n-word}{20}
\ebxdef{esann-top100-main-GFP-silo}{3.615}
\ebxdef{esann-top100-main-GFP-silo-n}{20}
\ebxdef{esann-top100-main-GFP-silo-n-word}{20}
\ebxdef{esann-top100-main-LGK-masked-mean}{0.042}
\ebxdef{esann-top100-main-LGK-masked-mean-n}{20}
\ebxdef{esann-top100-main-LGK-masked-mean-n-word}{20}
\ebxdef{esann-top100-main-LGK-ours}{0.042}
\ebxdef{esann-top100-main-LGK-ours-n}{20}
\ebxdef{esann-top100-main-LGK-ours-n-word}{20}
\ebxdef{esann-top100-main-LGK-silo}{0.042}
\ebxdef{esann-top100-main-LGK-silo-n}{20}
\ebxdef{esann-top100-main-LGK-silo-n-word}{20}
\ebxdef{esann-top100-main-Pab1-masked-mean}{1.546}
\ebxdef{esann-top100-main-Pab1-masked-mean-n}{20}
\ebxdef{esann-top100-main-Pab1-masked-mean-n-word}{20}
\ebxdef{esann-top100-main-Pab1-ours}{1.606}
\ebxdef{esann-top100-main-Pab1-ours-n}{20}
\ebxdef{esann-top100-main-Pab1-ours-n-word}{20}
\ebxdef{esann-top100-main-Pab1-silo}{1.674}
\ebxdef{esann-top100-main-Pab1-silo-n}{20}
\ebxdef{esann-top100-main-Pab1-silo-n-word}{20}
\ebxdef{esann-top100-main-TEM-masked-mean}{1.231}
\ebxdef{esann-top100-main-TEM-masked-mean-n}{20}
\ebxdef{esann-top100-main-TEM-masked-mean-n-word}{20}
\ebxdef{esann-top100-main-TEM-ours}{1.231}
\ebxdef{esann-top100-main-TEM-ours-n}{20}
\ebxdef{esann-top100-main-TEM-ours-n-word}{20}
\ebxdef{esann-top100-main-TEM-silo}{1.231}
\ebxdef{esann-top100-main-TEM-silo-n}{20}
\ebxdef{esann-top100-main-TEM-silo-n-word}{20}
\ebxdef{esann-top100-main-UBE2I-masked-mean}{2.995}
\ebxdef{esann-top100-main-UBE2I-masked-mean-n}{20}
\ebxdef{esann-top100-main-UBE2I-masked-mean-n-word}{20}
\ebxdef{esann-top100-main-UBE2I-ours}{2.995}
\ebxdef{esann-top100-main-UBE2I-ours-n}{20}
\ebxdef{esann-top100-main-UBE2I-ours-n-word}{20}
\ebxdef{esann-top100-main-UBE2I-silo}{2.995}
\ebxdef{esann-top100-main-UBE2I-silo-n}{20}
\ebxdef{esann-top100-main-UBE2I-silo-n-word}{20}
\ebxdef{esann-top100-main-all-n-better}{3}
\ebxdef{esann-top100-main-all-n-better-word}{3}
\ebxdef{esann-top100-main-all-n-environments}{8}
\ebxdef{esann-top100-main-all-n-environments-word}{8}
\ebxdef{esann-top100-main-any-n-worse}{0}
\ebxdef{esann-top100-main-any-n-worse-word}{none}
\ebxdef{esann-top100-main-max-proposed-AAV-liver}{0.0087}
\ebxdef{esann-top100-main-max-proposed-AAV-liver-hi}{0.0189}
\ebxdef{esann-top100-main-max-proposed-AAV-liver-lo}{-0.0008}
\ebxdef{esann-top100-main-max-proposed-AAV-liver-n}{20}
\ebxdef{esann-top100-main-max-proposed-AAV-liver-n-word}{20}
\ebxdef{esann-top100-main-max-proposed-AMIE}{0.0017}
\ebxdef{esann-top100-main-max-proposed-AMIE-hi}{0.0030}
\ebxdef{esann-top100-main-max-proposed-AMIE-lo}{0.0004}
\ebxdef{esann-top100-main-max-proposed-AMIE-n}{20}
\ebxdef{esann-top100-main-max-proposed-AMIE-n-word}{20}
\ebxdef{esann-top100-main-max-proposed-E4B}{0.031}
\ebxdef{esann-top100-main-max-proposed-E4B-hi}{0.049}
\ebxdef{esann-top100-main-max-proposed-E4B-lo}{0.013}
\ebxdef{esann-top100-main-max-proposed-E4B-n}{20}
\ebxdef{esann-top100-main-max-proposed-E4B-n-word}{20}
\ebxdef{esann-top100-main-max-proposed-GFP}{0.0013}
\ebxdef{esann-top100-main-max-proposed-GFP-hi}{0.0024}
\ebxdef{esann-top100-main-max-proposed-GFP-lo}{0.0001}
\ebxdef{esann-top100-main-max-proposed-GFP-n}{20}
\ebxdef{esann-top100-main-max-proposed-GFP-n-word}{20}
\ebxdef{esann-top100-main-max-proposed-LGK}{-0.00017}
\ebxdef{esann-top100-main-max-proposed-LGK-hi}{0.00071}
\ebxdef{esann-top100-main-max-proposed-LGK-lo}{-0.00107}
\ebxdef{esann-top100-main-max-proposed-LGK-n}{20}
\ebxdef{esann-top100-main-max-proposed-LGK-n-word}{20}
\ebxdef{esann-top100-main-max-proposed-Pab1}{-0.080}
\ebxdef{esann-top100-main-max-proposed-Pab1-hi}{0.143}
\ebxdef{esann-top100-main-max-proposed-Pab1-lo}{-0.306}
\ebxdef{esann-top100-main-max-proposed-Pab1-n}{20}
\ebxdef{esann-top100-main-max-proposed-Pab1-n-word}{20}
\ebxdef{esann-top100-main-max-proposed-TEM}{-0.00045}
\ebxdef{esann-top100-main-max-proposed-TEM-hi}{0.00006}
\ebxdef{esann-top100-main-max-proposed-TEM-lo}{-0.00094}
\ebxdef{esann-top100-main-max-proposed-TEM-n}{20}
\ebxdef{esann-top100-main-max-proposed-TEM-n-word}{20}
\ebxdef{esann-top100-main-max-proposed-UBE2I}{-0.0001}
\ebxdef{esann-top100-main-max-proposed-UBE2I-hi}{0.0015}
\ebxdef{esann-top100-main-max-proposed-UBE2I-lo}{-0.0017}
\ebxdef{esann-top100-main-max-proposed-UBE2I-n}{20}
\ebxdef{esann-top100-main-max-proposed-UBE2I-n-word}{20}
\ebxdef{esann-top100-main-max-proposed-n-better}{3}
\ebxdef{esann-top100-main-max-proposed-n-better-word}{3}
\ebxdef{esann-top100-main-max-proposed-n-environments}{8}
\ebxdef{esann-top100-main-max-proposed-n-environments-word}{8}
\ebxdef{esann-top100-main-max-proposed-n-equal}{5}
\ebxdef{esann-top100-main-max-proposed-n-equal-word}{5}
\ebxdef{esann-top100-main-max-proposed-n-not-worse}{8}
\ebxdef{esann-top100-main-max-proposed-n-not-worse-word}{8}
\ebxdef{esann-top100-main-max-proposed-n-worse}{0}
\ebxdef{esann-top100-main-max-proposed-n-worse-word}{none}
\ebxdef{esann-top100-main-max-proposed-poi}{0.561}
\ebxdef{esann-top100-main-max-proposed-poi-hi}{0.618}
\ebxdef{esann-top100-main-max-proposed-poi-lo}{0.496}
\ebxdef{esann-top100-main-top100-proposed-AAV-liver}{0.0079}
\ebxdef{esann-top100-main-top100-proposed-AAV-liver-hi}{0.0167}
\ebxdef{esann-top100-main-top100-proposed-AAV-liver-lo}{-0.0005}
\ebxdef{esann-top100-main-top100-proposed-AAV-liver-n}{20}
\ebxdef{esann-top100-main-top100-proposed-AAV-liver-n-word}{20}
\ebxdef{esann-top100-main-top100-proposed-AMIE}{0.0018}
\ebxdef{esann-top100-main-top100-proposed-AMIE-hi}{0.0034}
\ebxdef{esann-top100-main-top100-proposed-AMIE-lo}{0.0003}
\ebxdef{esann-top100-main-top100-proposed-AMIE-n}{20}
\ebxdef{esann-top100-main-top100-proposed-AMIE-n-word}{20}
\ebxdef{esann-top100-main-top100-proposed-E4B}{0.049}
\ebxdef{esann-top100-main-top100-proposed-E4B-hi}{0.075}
\ebxdef{esann-top100-main-top100-proposed-E4B-lo}{0.023}
\ebxdef{esann-top100-main-top100-proposed-E4B-n}{20}
\ebxdef{esann-top100-main-top100-proposed-E4B-n-word}{20}
\ebxdef{esann-top100-main-top100-proposed-GFP}{0.0014}
\ebxdef{esann-top100-main-top100-proposed-GFP-hi}{0.0025}
\ebxdef{esann-top100-main-top100-proposed-GFP-lo}{0.0001}
\ebxdef{esann-top100-main-top100-proposed-GFP-n}{20}
\ebxdef{esann-top100-main-top100-proposed-GFP-n-word}{20}
\ebxdef{esann-top100-main-top100-proposed-LGK}{-0.00042}
\ebxdef{esann-top100-main-top100-proposed-LGK-hi}{0.00044}
\ebxdef{esann-top100-main-top100-proposed-LGK-lo}{-0.00132}
\ebxdef{esann-top100-main-top100-proposed-LGK-n}{20}
\ebxdef{esann-top100-main-top100-proposed-LGK-n-word}{20}
\ebxdef{esann-top100-main-top100-proposed-Pab1}{-0.069}
\ebxdef{esann-top100-main-top100-proposed-Pab1-hi}{0.180}
\ebxdef{esann-top100-main-top100-proposed-Pab1-lo}{-0.327}
\ebxdef{esann-top100-main-top100-proposed-Pab1-n}{20}
\ebxdef{esann-top100-main-top100-proposed-Pab1-n-word}{20}
\ebxdef{esann-top100-main-top100-proposed-TEM}{-0.00001}
\ebxdef{esann-top100-main-top100-proposed-TEM-hi}{0.00040}
\ebxdef{esann-top100-main-top100-proposed-TEM-lo}{-0.00043}
\ebxdef{esann-top100-main-top100-proposed-TEM-n}{20}
\ebxdef{esann-top100-main-top100-proposed-TEM-n-word}{20}
\ebxdef{esann-top100-main-top100-proposed-UBE2I}{0.0003}
\ebxdef{esann-top100-main-top100-proposed-UBE2I-hi}{0.0017}
\ebxdef{esann-top100-main-top100-proposed-UBE2I-lo}{-0.0011}
\ebxdef{esann-top100-main-top100-proposed-UBE2I-n}{20}
\ebxdef{esann-top100-main-top100-proposed-UBE2I-n-word}{20}
\ebxdef{esann-top100-main-top100-proposed-n-better}{3}
\ebxdef{esann-top100-main-top100-proposed-n-better-word}{3}
\ebxdef{esann-top100-main-top100-proposed-n-environments}{8}
\ebxdef{esann-top100-main-top100-proposed-n-environments-word}{8}
\ebxdef{esann-top100-main-top100-proposed-n-equal}{5}
\ebxdef{esann-top100-main-top100-proposed-n-equal-word}{5}
\ebxdef{esann-top100-main-top100-proposed-n-not-worse}{8}
\ebxdef{esann-top100-main-top100-proposed-n-not-worse-word}{8}
\ebxdef{esann-top100-main-top100-proposed-n-worse}{0}
\ebxdef{esann-top100-main-top100-proposed-n-worse-word}{none}
\ebxdef{esann-top100-main-top100-proposed-poi}{0.576}
\ebxdef{esann-top100-main-top100-proposed-poi-hi}{0.634}
\ebxdef{esann-top100-main-top100-proposed-poi-lo}{0.513}
\ebxdef{esann-top100-n-environments}{8}
\ebxdef{esann-top100-n-environments-word}{8}
\ebxdef{esann-top100-ours-n-below-round0}{0}
\ebxdef{esann-top100-ours-n-below-round0-word}{none}
\ebxdef{esann-top100-pex-n-below-round0}{0}
\ebxdef{esann-top100-pex-n-below-round0-word}{none}
\ebxdef{esann-top100-ppo-n-below-round0}{8}
\ebxdef{esann-top100-ppo-n-below-round0-word}{8}
\ebxdef{esann-top100-prospero-n-below-round0}{1}
\ebxdef{esann-top100-prospero-n-below-round0-word}{1}
\ebxdef{esann-top100-random-n-below-round0}{8}
\ebxdef{esann-top100-random-n-below-round0-word}{8}
\ebxdef{esann-top100-silo-n-below-round0}{0}
\ebxdef{esann-top100-silo-n-below-round0-word}{none}
\ebxdef{esann-twin-AMIE-phi-ref}{0.97}
\ebxdef{esann-twin-AMIE-proxy-slice-rho}{0.29}
\ebxdef{esann-twin-AMIE-slice-rho}{0.26}
\ebxdef{esann-twin-nphi-ref-over-proxy-slice-rho}{1}
\ebxdef{esann-twin-nphi-ref-over-proxy-slice-rho-word}{1}
\ebxdef{esann-twin-nphi-ref-over-slice-rho}{1}
\ebxdef{esann-twin-nphi-ref-over-slice-rho-word}{1}
\ebxdef{esann-twin-nproxy-slice-rho-over-phi-ref}{0}
\ebxdef{esann-twin-nproxy-slice-rho-over-phi-ref-word}{none}
\ebxdef{esann-twin-nproxy-slice-rho-over-slice-rho}{1}
\ebxdef{esann-twin-nproxy-slice-rho-over-slice-rho-word}{1}
\ebxdef{esann-twin-nslice-rho-over-phi-ref}{0}
\ebxdef{esann-twin-nslice-rho-over-phi-ref-word}{none}
\ebxdef{esann-twin-nslice-rho-over-proxy-slice-rho}{0}
\ebxdef{esann-twin-nslice-rho-over-proxy-slice-rho-word}{none}
\ebxdef{esann-twin-ntasks}{1}
\ebxdef{esann-twin-ntasks-word}{1}
\ebxdef{esann-twin-phi-ref-max}{0.97}
\ebxdef{esann-twin-phi-ref-median}{0.97}
\ebxdef{esann-twin-phi-ref-min}{0.97}
\ebxdef{esann-twin-phi-ref-pooled}{0.97}
\ebxdef{esann-twin-phi-ref-sd-max}{0.01}
\ebxdef{esann-twin-proxy-slice-rho-max}{0.29}
\ebxdef{esann-twin-proxy-slice-rho-median}{0.29}
\ebxdef{esann-twin-proxy-slice-rho-min}{0.29}
\ebxdef{esann-twin-proxy-slice-rho-pooled}{0.29}
\ebxdef{esann-twin-proxy-slice-rho-sd-max}{0.17}
\ebxdef{esann-twin-slice-rho-max}{0.26}
\ebxdef{esann-twin-slice-rho-median}{0.26}
\ebxdef{esann-twin-slice-rho-min}{0.26}
\ebxdef{esann-twin-slice-rho-pooled}{0.26}
\ebxdef{esann-twin-slice-rho-sd-max}{0.05}
\ebxdef{esann-vs-best-max-proposed-AAV-liver-pct}{1.19}
\ebxdef{esann-vs-best-max-proposed-AAV-liver-ref}{SILO}
\ebxdef{esann-vs-best-max-proposed-AMIE-pct}{0.67}
\ebxdef{esann-vs-best-max-proposed-AMIE-ref}{SILO}
\ebxdef{esann-vs-best-max-proposed-E4B-pct}{0.38}
\ebxdef{esann-vs-best-max-proposed-E4B-ref}{SILO}
\ebxdef{esann-vs-best-max-proposed-GFP-pct}{0.04}
\ebxdef{esann-vs-best-max-proposed-GFP-ref}{SILO}
\ebxdef{esann-vs-best-max-proposed-LGK-pct}{-0.40}
\ebxdef{esann-vs-best-max-proposed-LGK-ref}{SILO}
\ebxdef{esann-vs-best-max-proposed-Pab1-pct}{-4.45}
\ebxdef{esann-vs-best-max-proposed-Pab1-ref}{SILO}
\ebxdef{esann-vs-best-max-proposed-TEM-pct}{-0.04}
\ebxdef{esann-vs-best-max-proposed-TEM-ref}{SILO}
\ebxdef{esann-vs-best-max-proposed-UBE2I-pct}{-0.00}
\ebxdef{esann-vs-best-max-proposed-UBE2I-ref}{SILO}
\ebxdef{esann-vs-best-max-proposed-n-environments}{8}
\ebxdef{esann-vs-best-max-proposed-n-environments-word}{8}
\ebxdef{esann-vs-best-max-proposed-n-improved}{4}
\ebxdef{esann-vs-best-max-proposed-n-improved-word}{4}
\ebxdef{esann-vs-best-max-proposed-n-pairs}{160}
\ebxdef{esann-vs-best-max-proposed-n-pairs-word}{160}
\ebxdef{esann-vs-best-max-proposed-n-ref-pool}{11}
\ebxdef{esann-vs-best-max-proposed-n-ref-pool-word}{11}
\ebxdef{esann-vs-best-max-proposed-n-refs}{1}
\ebxdef{esann-vs-best-max-proposed-n-refs-word}{1}
\ebxdef{esann-vs-best-max-proposed-p}{0.0688}
\ebxdef{esann-vs-best-max-proposed-pct-max}{1.19}
\ebxdef{esann-vs-best-max-proposed-pct-mean}{-0.33}
\ebxdef{esann-vs-best-max-proposed-pct-min}{-4.45}
\ebxdef{esann-vs-best-max-proposed-poi}{0.561}
\ebxdef{esann-vs-best-max-proposed-poi-hi}{0.618}
\ebxdef{esann-vs-best-max-proposed-poi-lo}{0.496}
\ebxdef{esann-vs-best-max-proposed-refs}{SILO}
\ebxdef{esann-vs-best-top100-proposed-AAV-liver-pct}{1.14}
\ebxdef{esann-vs-best-top100-proposed-AAV-liver-ref}{SILO}
\ebxdef{esann-vs-best-top100-proposed-AMIE-pct}{0.72}
\ebxdef{esann-vs-best-top100-proposed-AMIE-ref}{SILO}
\ebxdef{esann-vs-best-top100-proposed-E4B-pct}{0.61}
\ebxdef{esann-vs-best-top100-proposed-E4B-ref}{SILO}
\ebxdef{esann-vs-best-top100-proposed-GFP-pct}{0.04}
\ebxdef{esann-vs-best-top100-proposed-GFP-ref}{SILO}
\ebxdef{esann-vs-best-top100-proposed-LGK-pct}{-1.01}
\ebxdef{esann-vs-best-top100-proposed-LGK-ref}{SILO}
\ebxdef{esann-vs-best-top100-proposed-Pab1-pct}{-4.10}
\ebxdef{esann-vs-best-top100-proposed-Pab1-ref}{SILO}
\ebxdef{esann-vs-best-top100-proposed-TEM-pct}{-0.00}
\ebxdef{esann-vs-best-top100-proposed-TEM-ref}{SILO}
\ebxdef{esann-vs-best-top100-proposed-UBE2I-pct}{0.01}
\ebxdef{esann-vs-best-top100-proposed-UBE2I-ref}{SILO}
\ebxdef{esann-vs-best-top100-proposed-n-environments}{8}
\ebxdef{esann-vs-best-top100-proposed-n-environments-word}{8}
\ebxdef{esann-vs-best-top100-proposed-n-improved}{5}
\ebxdef{esann-vs-best-top100-proposed-n-improved-word}{5}
\ebxdef{esann-vs-best-top100-proposed-n-pairs}{160}
\ebxdef{esann-vs-best-top100-proposed-n-pairs-word}{160}
\ebxdef{esann-vs-best-top100-proposed-n-ref-pool}{11}
\ebxdef{esann-vs-best-top100-proposed-n-ref-pool-word}{11}
\ebxdef{esann-vs-best-top100-proposed-n-refs}{1}
\ebxdef{esann-vs-best-top100-proposed-n-refs-word}{1}
\ebxdef{esann-vs-best-top100-proposed-p}{0.0361}
\ebxdef{esann-vs-best-top100-proposed-pct-max}{1.14}
\ebxdef{esann-vs-best-top100-proposed-pct-mean}{-0.32}
\ebxdef{esann-vs-best-top100-proposed-pct-min}{-4.10}
\ebxdef{esann-vs-best-top100-proposed-poi}{0.576}
\ebxdef{esann-vs-best-top100-proposed-poi-hi}{0.634}
\ebxdef{esann-vs-best-top100-proposed-poi-lo}{0.513}
\ebxdef{esann-vs-best-top100-proposed-refs}{SILO}
\ebxdef{esann-vs-silo-max-proposed-AAV-liver-pct}{1.19}
\ebxdef{esann-vs-silo-max-proposed-AMIE-pct}{0.67}
\ebxdef{esann-vs-silo-max-proposed-E4B-pct}{0.38}
\ebxdef{esann-vs-silo-max-proposed-GFP-pct}{0.04}
\ebxdef{esann-vs-silo-max-proposed-LGK-pct}{-0.40}
\ebxdef{esann-vs-silo-max-proposed-Pab1-pct}{-4.45}
\ebxdef{esann-vs-silo-max-proposed-TEM-pct}{-0.04}
\ebxdef{esann-vs-silo-max-proposed-UBE2I-pct}{-0.00}
\ebxdef{esann-vs-silo-max-proposed-n-environments}{8}
\ebxdef{esann-vs-silo-max-proposed-n-environments-word}{8}
\ebxdef{esann-vs-silo-max-proposed-n-improved}{4}
\ebxdef{esann-vs-silo-max-proposed-n-improved-word}{4}
\ebxdef{esann-vs-silo-max-proposed-n-pairs}{160}
\ebxdef{esann-vs-silo-max-proposed-n-pairs-word}{160}
\ebxdef{esann-vs-silo-max-proposed-p}{0.0688}
\ebxdef{esann-vs-silo-max-proposed-pct-max}{1.19}
\ebxdef{esann-vs-silo-max-proposed-pct-mean}{-0.33}
\ebxdef{esann-vs-silo-max-proposed-pct-min}{-4.45}
\ebxdef{esann-vs-silo-max-proposed-poi}{0.561}
\ebxdef{esann-vs-silo-max-proposed-poi-hi}{0.618}
\ebxdef{esann-vs-silo-max-proposed-poi-lo}{0.496}
\ebxdef{esann-vs-silo-top100-proposed-AAV-liver-pct}{1.14}
\ebxdef{esann-vs-silo-top100-proposed-AMIE-pct}{0.72}
\ebxdef{esann-vs-silo-top100-proposed-E4B-pct}{0.61}
\ebxdef{esann-vs-silo-top100-proposed-GFP-pct}{0.04}
\ebxdef{esann-vs-silo-top100-proposed-LGK-pct}{-1.01}
\ebxdef{esann-vs-silo-top100-proposed-Pab1-pct}{-4.10}
\ebxdef{esann-vs-silo-top100-proposed-TEM-pct}{-0.00}
\ebxdef{esann-vs-silo-top100-proposed-UBE2I-pct}{0.01}
\ebxdef{esann-vs-silo-top100-proposed-n-environments}{8}
\ebxdef{esann-vs-silo-top100-proposed-n-environments-word}{8}
\ebxdef{esann-vs-silo-top100-proposed-n-improved}{5}
\ebxdef{esann-vs-silo-top100-proposed-n-improved-word}{5}
\ebxdef{esann-vs-silo-top100-proposed-n-pairs}{160}
\ebxdef{esann-vs-silo-top100-proposed-n-pairs-word}{160}
\ebxdef{esann-vs-silo-top100-proposed-p}{0.0361}
\ebxdef{esann-vs-silo-top100-proposed-pct-max}{1.14}
\ebxdef{esann-vs-silo-top100-proposed-pct-mean}{-0.32}
\ebxdef{esann-vs-silo-top100-proposed-pct-min}{-4.10}
\ebxdef{esann-vs-silo-top100-proposed-poi}{0.576}
\ebxdef{esann-vs-silo-top100-proposed-poi-hi}{0.634}
\ebxdef{esann-vs-silo-top100-proposed-poi-lo}{0.513}

\newcommand{\Att}{\mathrm{Att}}
\newcommand{\Marg}{\mathrm{Marg}}
\newcommand{\Ala}{\mathrm{Ala}}

\newcommand{\Figref}[1]{Figure~\ref{#1}}

\newcommand{\tabref}[1]{Table~\ref{#1}}
\newcommand{\Eqref}[1]{Equation~\ref{#1}}

\usepackage[acronym,nomain,nopostdot]{glossaries}
\makenoidxglossaries
\glsdisablehyper
\newacronym{al}{AL}{active learning}
\newacronym{iqm}{IQM}{interquartile mean}
\newacronym{poi}{PoI}{probability of improvement}
\newacronym{ci}{CI}{confidence interval}
\newacronym{ebx}{EbX}{ExploreByExplaining}

\begin{document}

\title{EbX: Explanation-Guided Acquisition for Active Learning
      under Expensive Oracles\thanks{Submitted to ESANN 2027, 35th European Symposium on Artificial Neural Networks, Computational Intelligence and Machine Learning, Bruges, Belgium, 21--23 April 2027.}}

\author{Yannick Vogt$^{1,2}$, Kiana Farhadyar$^{1,3}$, Mehdi Naouar$^{1,2}$,
      \\
      Maria Kalweit$^{1,2,3}$ and Gabriel Kalweit$^{2,1}$
      \thanks{This project was funded by CRIION gGmbH (Collaborative Research Institute
            Intelligent Oncology) with grant No. 2022010. This work was also partly funded as part of BrainLinks-BrainTools, which is supported by the Federal Ministry of Economics, Science and Arts of Baden-W\"urttemberg within the sustainability program for projects of the Excellence Initiative II.
            The authors acknowledge support by the
            High Performance and Cloud Computing Group at the Zentrum f\"ur Datenverarbeitung of
            the University of T\"ubingen, the state of Baden-W\"urttemberg through bwHPC and the
            German Research Foundation (DFG) for funding under ``Project number 455787709''
            (bwForCluster BinAC 2).}
      \vspace{.3cm}\\
      1- University of Freiburg - Freiburg - Germany
      \vspace{.1cm}\\
      2- Collaborative Research Institute Intelligent Oncology - Freiburg - Germany
      \vspace{.1cm}\\
      3- IMBIT//BrainLinks-BrainTools - Freiburg - Germany
}

\maketitle

\begin{abstract}
      In many real-world search problems, obtaining ground-truth labels is expensive.
      Biological sequence design is one such problem, where the positions governing function
      are often unknown a priori. Although general active learning methods apply to this
      setting, the leading approaches on protein design benchmarks rely on hand-designed,
      domain-specific features. We introduce \gls{ebx}, a learned alternative to the alanine
      scan used by SILO, the strongest method in our comparison. Viewing this scan as a
      removal-based explanation, \gls{ebx} replaces its application-specific alanine
      substitutions with Shapley-based attribution from a learned, mask-aware model.
      Across
      \ebxnum{esann-vs-best-max-proposed-n-environments} protein environments and
      \ebxnum{esann-vs-best-max-proposed-n-ref-pool} baselines, without additional
      hyperparameter tuning, \gls{ebx} significantly improves on SILO in
      \ebxnum{esann-top100-main-all-n-better} environments, with significant deterioration in
      \ebxnum{esann-top100-main-any-n-worse-word}, for both
      the best proposed fitness and the mean fitness of the top $100$ proposed sequences.
      A learned, residue-independent removal-based score is therefore a valid replacement for
      protein-specific alanine scanning, and needs no predefined replacement residue.

\end{abstract}

\section{Introduction}
\label{sec:intro}

Search problems where ground-truth measurements are expensive can be addressed using \gls{al}. There, a proxy model
is trained on existing observations, candidates are generated and scored, and an acquisition
rule selects a small batch for oracle evaluation
\citep{kmicikiewiczProSperoActiveLearning2025a, khanna-reiterOracleBudgetedProteinDesign2026}.
Protein engineering \citep{arnoldDesignDirectedEvolution1998} is one such task: it involves exploring a
space of $20^L$ sequences whose fitness is determined by costly wet-lab measurement. Frequently, the specific positions that permit substitutions and those which are functionally conserved are not known a priori. Furthermore, mutations at conserved positions have been shown to compromise function
\citep{kimImprovedOffpolicyReinforcement2025}. Yet most published proposals treat every
position alike \citep{khanna-reiterOracleBudgetedProteinDesign2026}.
The specialised methods for this setting, ProSpero and SILO, are inspired by the wet-lab
technique of alanine scanning \citep{morrisonCombinatorialAlaninescanning2001}. Carried out
against the proxy, it is a hand-designed, domain-specific test of a position's tolerance.
Read as a removal-based explanation, where a position is removed by substituting alanine and
scored by the drop in predicted fitness, the scan belongs to a family whose general
instrument is the Shapley value \citep{covertExplainingRemovingUnified2021}.
Originating in cooperative game theory, Shapley values distribute a model's prediction among
its input features: here, predicted fitness among sequence positions. This gives one attribution per position, and defines removal by
marginalising over a position rather than by substituting a particular residue. We hypothesise that this makes them well suited to replacing the
protein-specific scan underlying the strongest published results on protein design benchmarks.
Explanations have previously guided sequence design: IDEAS
\citep{pandeyInterpretabilityDrivenEvolutionary2026} mutates positions an explainable model
identifies as non-critical, steering candidate generation. In contrast, we leave the generating
policy unchanged and use attribution to decide which candidates are measured.

We introduce \gls{ebx}, which replaces SILO's alanine-scan term with Shapley attributions that
marginalise over the edited positions, computed from a mask-aware model for partial sequences
and amortised with FastSHAP \citep{jethaniFastSHAPRealTimeShapley2021}. We evaluate the method
across \ebxnum{esann-vs-best-max-proposed-n-environments} protein environments and
\ebxnum{esann-vs-best-max-proposed-n-ref-pool} baselines.

\section{EbX: Explanation-guided acquisition}
\label{sec:method}

\subsection{Background: active learning and alanine scanning}
\label{sec:silo-score}

In \gls{al}, the design task is formulated over $R$ rounds. Starting from an initial
oracle-labelled dataset
$\mathcal{D}_0$ of sequences $x \in \Sigma^L$ over the $20$-residue alphabet $\Sigma$, each round
$r \in \{1,\dots,R\}$ derives $k$ candidates for costly oracle evaluation, whose labels extend the dataset to
$\mathcal{D}_{r}$. To estimate fitness beyond the labelled data, a proxy $\hat{g}_r$ of the
oracle $f$ is fit on $\mathcal{D}_{r-1}$ every round.

Writing $E(x)$ for the positions at which a candidate $x$ was edited and $A(x)$ for $x$ with
every position in $E(x)$ set to alanine \citep{morrisonCombinatorialAlaninescanning2001}, the
proxy's prediction for $A(x)$ is a counterfactual: what the candidate is worth once its edited
positions are taken away.
That makes the scan an instance of removal-based explanation, where alanine takes the role of a neutral default value \citep{covertExplainingRemovingUnified2021}.
SILO uses the scan in its acquisition rule, ranking a candidate $x$ that its policy produced from
a seed sequence by editing $E(x)$ with
\begin{equation}
      S_{\Ala}(x) = \underbrace{\big[\mu(x) + \gamma_1 \sigma(x)\big]}_{\text{proxy}}
      \; + \; \underbrace{\big[\mu(A(x)) + \gamma_2 \sigma(A(x))\big]}_{\text{alanine term}},
      \label{eq:silo}
\end{equation}
where $\mu$ and $\sigma$ are the mean and standard deviation of the proxy ensemble and $\gamma_1, \gamma_2$ are weighting hyperparameters
\citep{khanna-reiterOracleBudgetedProteinDesign2026}. A low alanine term indicates that the
protein does not tolerate the candidate's edits at those positions.

\subsection{Attributing fitness via marginals}
\label{sec:attribution}

Rather than replacing edited residues with alanine, we mask the corresponding positions and
estimate the candidate's value conditioned on the remaining ones. This avoids evaluating
sequences carrying several alanine substitutions, which lie outside the proxy's training
distribution, and depends on no particular replacement residue. It does require a value
function for partially observed sequences, which the proxy does not supply, so we fit a
\emph{mask model} beside it, inspired by the surrogate of
\citet{jethaniFastSHAPRealTimeShapley2021} but on the oracle labels rather than on the proxy's
predictions, so that the explanation neither inherits the proxy's errors nor compounds them
with its own. It mirrors the proxy architecture
and is trained with random subset masking: for each example we draw the number of visible
positions uniformly from $\{0,\dots,L\}$, then that many positions uniformly. Masked positions
are represented by all-zero one-hot vectors. It
therefore estimates $\mathbb{E}[y \mid x_S]$ under the training distribution, and we write
$v(x_S)$ for its prediction when only the positions in $S$ are revealed, $v(x)$ at full input
and $v(x_\emptyset)$ at the empty one.
Writing $U(x)$ for the positions a candidate leaves unedited, marginalising over the edited
ones already supplies a drop-in replacement for the alanine term: $v(x_{U(x)})$, the candidate
scored with its edits marginalised out rather than set to alanine, giving
$S_{\Marg}(x) = [\mu(x) + \gamma_1 \sigma(x)] + v(x_{U(x)})$. This uses only its
unedited positions and therefore neglects interactions involving the edited ones. Shapley
values instead average each position's
marginal contribution over all contexts and split an interaction equally among the positions
taking part \citep{covertExplainingRemovingUnified2021}.

Computing an exact Shapley value per position costs a number of mask model evaluations exponential
in $L$, so we amortise it, paying that cost once in training. The explainer $\phi : \Sigma^L \to \mathbb{R}^L$ returns one value per
position in a single forward pass and is trained with the FastSHAP objective
\citep{jethaniFastSHAPRealTimeShapley2021},
\begin{equation*}
      \min_{\phi} \; \mathbb{E}_{x} \, \mathbb{E}_{S \sim w}
      \Big[ \big( v(x_S) - v(x_\emptyset) - \mathbf{1}_S^{\top} \phi(x) \big)^2 \Big] .
\end{equation*}
Subsets are sampled from the
Shapley kernel \citep{lundbergUnifiedApproachInterpreting2017a}: we first draw a cardinality
$s$ with $w(s) \propto (L-1) / (s(L-s))$, then a subset uniformly among those of that size.
FastSHAP's additive normalisation is applied to $\phi$ in training and at inference, so
$\sum_{l} \phi(x)_l = v(x) - v(x_\emptyset)$ holds by construction.
Subtracting the attribution assigned to the edited positions from the candidate's predicted
value yields the attribution term
\begin{equation*}
      \Att(x) \;=\; v(x) - \sum_{i \in E(x)} \phi(x)_i
      \;=\; v(x_\emptyset) + \sum_{l \notin E(x)} \phi(x)_l .
\end{equation*}
$\Att(x)$ is that additive allocation evaluated at the unedited positions, not the value of
the candidate with its edits withheld: it keeps the share of every interaction the Shapley
split assigns to those positions, including interactions with edited ones, and coincides with
$v(x_{U(x)})$ only where $v$ is additive. We replace the upper confidence bound forming the alanine term
of \Eqref{eq:silo} with $\Att(x)$, which introduces no uncertainty bonus of its own. The
resulting acquisition score is
$S_{\Att}(x) = [\mu(x) + \gamma_1 \sigma(x)] + \Att(x)$. To keep the comparison fair, we add
only the mask model and its explainer and leave every other setting as published by
\citet{khanna-reiterOracleBudgetedProteinDesign2026}.
The mask model and its explainer are the only additions to SILO's pipeline: we keep SILO's
published hyperparameters and re-tune none of them for $S_{\Att}$.

\section{Experiments}
\label{sec:experiments}

\subsection{Setup}
\label{sec:setup}
\begin{figure}[tp]
\centering
\includegraphics[width=\linewidth,height=0.88\textheight,keepaspectratio]{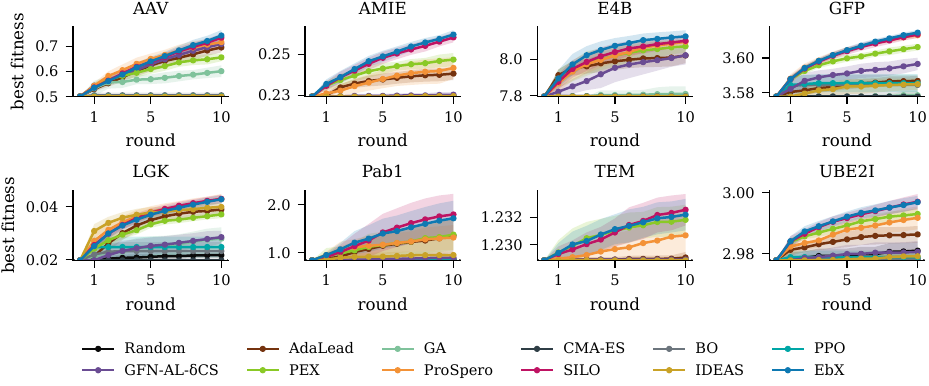}
\caption{Best true fitness so far by round, round $0$ being the initial set, on each of the 8 protein environments; mean over \ebxnum{esann-top100-main-AMIE-ours-n} replicates with a one-standard-deviation band. Each panel starts at that environment's initial-set maximum, so a method is above the axis only where it has improved on the sequences it was handed.}
\label{fig:esann-curves-d0}
\end{figure}
 
We evaluate on the \ebxnum{esann-max-n-environments} protein environments of
\citet{kmicikiewiczProSperoActiveLearning2025a} and
\citet{khanna-reiterOracleBudgetedProteinDesign2026}. We train no oracle of our own and take
both the published oracle weights and every initial set as the source papers distribute them
\citep{kmicikiewiczProSperoActiveLearning2025a,
      khanna-reiterOracleBudgetedProteinDesign2026, sinaiAdaLeadSimpleRobust2020}.
We compare against \ebxnum{esann-vs-best-max-proposed-n-ref-pool} baselines: random search, a genetic
algorithm (GA), CMA-ES, Bayesian optimisation and PPO, each as implemented and referenced in
FLEXS \citep{sinaiAdaLeadSimpleRobust2020}; and AdaLead \citep{sinaiAdaLeadSimpleRobust2020}, PEX
\citep{renProximalExplorationModelguided2022}, GFN-AL-$\delta$CS
\citep{kimImprovedOffpolicyReinforcement2025}, ProSpero
\citep{kmicikiewiczProSperoActiveLearning2025a}, SILO
\citep{khanna-reiterOracleBudgetedProteinDesign2026} and IDEAS
\citep{pandeyInterpretabilityDrivenEvolutionary2026}. All proxy-based methods use the same
ensemble architecture and configuration, with IDEAS as the exception because it retains its own
explainable model. We follow the active-learning settings of
\citet{khanna-reiterOracleBudgetedProteinDesign2026}, using $R = 10$ rounds of $k = 128$
oracle queries. Within each environment and replicate every method starts from the same initial
dataset, and we repeat the comparison over \ebxnum{esann-top100-main-AMIE-ours-n} paired
replicates.
Following \citet{khanna-reiterOracleBudgetedProteinDesign2026}, we report two metrics over the
unique sequences proposed across rounds $r \geq 1$: the best proposed fitness, their maximum,
and the top-$100$ mean, the mean fitness of the best $100$. We aggregate across environments with the \gls{poi}, whose \glspl{ci}
come from a stratified bootstrap of $2000$ resamples drawing replicates within each
environment.

\subsection{Results}
\label{sec:results}

\begin{table}[t]
\centering
\caption{Top-100 mean after 10 rounds, over \ebxnum{esann-top100-main-AMIE-ours-n} replicates. Last two columns: EbX $-$ SILO paired by replicate, bootstrap 95\% CI, bold excluding zero.}
\label{tab:esann-top100-main}
\scriptsize
\setlength{\tabcolsep}{2pt}
\begin{tabular}{lrrrrr}
\toprule
environment & SILO & $S_\mathrm{Marg}$ & EbX & $\Delta$ top-100 [95\% CI] & $\Delta$ best [95\% CI] \\
\midrule
AAV & 0.693 & 0.698 & 0.700 & +0.0079 [-0.0005, 0.0167] & +0.0087 [-0.0008, 0.0189] \\
AMIE & 0.255 & 0.257 & 0.257 & \textbf{+0.0018 [0.0003, 0.0034]} & \textbf{+0.0017 [0.0004, 0.0030]} \\
E4B & 8.057 & 8.093 & 8.106 & \textbf{+0.049 [0.023, 0.075]} & \textbf{+0.031 [0.013, 0.049]} \\
GFP & 3.615 & 3.616 & 3.616 & \textbf{+0.0014 [0.0001, 0.0025]} & \textbf{+0.0013 [0.0001, 0.0024]} \\
LGK & 0.042 & 0.042 & 0.042 & -0.00042 [-0.00132, 0.00044] & -0.00017 [-0.00107, 0.00071] \\
Pab1 & 1.674 & 1.546 & 1.606 & -0.069 [-0.327, 0.180] & -0.080 [-0.306, 0.143] \\
TEM & 1.231 & 1.231 & 1.231 & -0.00001 [-0.00043, 0.00040] & -0.00045 [-0.00094, 0.00006] \\
UBE2I & 2.995 & 2.995 & 2.995 & +0.0003 [-0.0011, 0.0017] & -0.0001 [-0.0017, 0.0015] \\
\bottomrule
\end{tabular}
\end{table}
 On every environment and on both metrics the strongest baseline is the same method,
\ebxnum{esann-vs-best-top100-proposed-refs}, so we compare against it throughout.
\Figref{fig:esann-curves-d0} draws the best proposed fitness by round, where \gls{ebx} finishes
highest on \ebxnum{esann-vs-best-max-proposed-n-improved} of the
\ebxnum{esann-vs-best-max-proposed-n-environments} environments.
\tabref{tab:esann-top100-main} reports the top-$100$ mean, on which it is highest on
\ebxnum{esann-vs-best-top100-proposed-n-improved}, beside the difference against SILO paired by
replicate.
On both metrics \gls{ebx} is significantly better than SILO on
\ebxnum{esann-top100-main-all-n-better} of the \ebxnum{esann-top100-main-all-n-environments} environments and
significantly worse on \ebxnum{esann-top100-main-any-n-worse-word}. Pooled, its \gls{poi} on the
top-$100$ mean is \ebxnum{esann-top100-main-top100-proposed-poi} (95\% CI
\ebxnum{esann-top100-main-top100-proposed-poi-lo}--%
\ebxnum{esann-top100-main-top100-proposed-poi-hi}), clear of the $0.5$ that
\citet{agarwalDeepReinforcementLearning2021} take as the threshold for significance. On the
best proposed fitness the estimate also favours \gls{ebx},
\ebxnum{esann-top100-main-max-proposed-poi} (95\% CI
\ebxnum{esann-top100-main-max-proposed-poi-lo}--%
\ebxnum{esann-top100-main-max-proposed-poi-hi}), although that interval remains inconclusive. Marginalisation alone, $S_{\Marg}$, is significantly
better than SILO on \ebxnum{esann-marg-vs-silo-top100-proposed-n-better} environments on the
top-$100$ mean and \ebxnum{esann-marg-vs-silo-max-proposed-n-better} on the best proposed
fitness, fewer
than \gls{ebx}. Together, these results suggest that a learned removal-based score can replace
protein-specific alanine scanning. \gls{ebx} does not significantly exceed $S_{\Marg}$ in any
environment on either metric, however, so the additional benefit of Shapley allocation over
marginalisation alone remains inconclusive.

We measure the explainer against the mask model a run fits, on AMIE and $D_0$ over five seeds.
Against reference Shapley values from that mask model, FastSHAP attains Spearman
\ebxnum{esann-twin-AMIE-phi-ref} $\pm$ \ebxnum{esann-twin-phi-ref-sd-max}. On the held-out tenth
the mask model reaches \ebxnum{esann-twin-AMIE-slice-rho} $\pm$
\ebxnum{esann-twin-slice-rho-sd-max} against the labels, and SILO's proxy, fit on the same data,
\ebxnum{esann-twin-AMIE-proxy-slice-rho} $\pm$ \ebxnum{esann-twin-proxy-slice-rho-sd-max}.
All results rely on in-silico oracles, whose architecture and training seed can influence the
resulting ranking of design methods \citep{suranaOverconfidentOraclesLimitations2024}. Our
re-runs reproduce the values \citet{khanna-reiterOracleBudgetedProteinDesign2026} and
\citet{kmicikiewiczProSperoActiveLearning2025a} report for AdaLead, PEX, ProSpero and SILO in
all environments except Pab1. For Pab1 the two source papers already disagree on most
baselines they share.

\section{Conclusion}
\label{sec:conclusion}

We introduce \gls{ebx}, which replaces SILO's hand-designed alanine scan with Shapley
attribution from a mask-aware model. By marginalising edited positions rather than substituting
a particular residue, \gls{ebx} removes the need for a protein-specific tolerance score. It
is never significantly worse than SILO, the strongest baseline in our experiments, and
significantly improves upon it on \ebxnum{esann-top100-main-all-n-better} of the
\ebxnum{esann-top100-main-all-n-environments} environments, in both the best proposed fitness
and the top-$100$ mean. Future work
will extend the analysis to RNA
and DNA design, where marginalisation remains defined and alanine scanning does not apply.

\begin{footnotesize}
      \bibliographystyle{unsrtnat}
      \bibliography{esann}
\end{footnotesize}

\end{document}